\documentclass[11pt]{article}
\usepackage[a4paper,margin=2.5cm]{geometry}
\usepackage{xcolor}
\usepackage[font=small,labelfont=bf]{caption}
\usepackage{natbib}
\usepackage[hidelinks]{hyperref}
\usepackage{url}
\usepackage{float}
\hypersetup{pdftitle={Adaloom: A Self-Improving Autonomous Software Factory with Shared Context and Isolated Execution}, pdfauthor={Gopi Balasingam, Karnan Seevaratnam}}
\usepackage{times}
\usepackage{latexsym}
\usepackage[T1]{fontenc}
\usepackage{graphicx}
\setkeys{Gin}{height=0.42\textheight,keepaspectratio}
\usepackage{amsmath}
\usepackage{booktabs}
\usepackage{array}
\usepackage{tabularx}
\usepackage{longtable}
\usepackage{enumitem}
\usepackage[section]{placeins}
\usepackage{needspace}
\usepackage{etoolbox}
\pretocmd{\section}{\Needspace{4\baselineskip}}{}{}
\pretocmd{\subsection}{\Needspace{3\baselineskip}}{}{}
\setlist{nosep,leftmargin=1.2em}

\title{Adaloom: A Self-Improving Autonomous Software Factory with Shared Context and Isolated Execution}

\author{
 \textbf{Gopi Balasingam\textsuperscript{1}},
 \textbf{Karnan Seevaratnam\textsuperscript{1}}
\\
 \textsuperscript{1}Manulife
\\[3pt]
 \small{\textbf{Correspondence:} Gopi Balasingam, \nolinkurl{gopi_balasingam@manulife.ca}}
}

\begin{document}
\maketitle

\begin{abstract}
Regulated enterprises can now generate code faster than they can review, test and approve it, so faster generation alone does not shorten delivery. The business intention behind Adaloom is to shorten the time from a request to an approved release and to lower the cost of delivery, while keeping human accountability, privacy protection and audit evidence intact. This paper reports the design and component evidence; it does not yet measure those business outcomes. We present Adaloom, an autonomous software factory optimized for regulated industries that connects request intake, specification, implementation, testing, review and release around two human approval gates. Agents perform the work between the gates; people approve acceptance criteria and authorize changes. Successful end-to-end factory runs demonstrate the integration of these stages into a connected delivery workflow. The architecture combines micro-VM isolation for untrusted agent-executed code, independently executed checks, a privacy and injection boundary, self-improvement through adaptive learning, shared-context reuse and pre-call budget controls. The shared context is organized as a knowledge graph whose nodes and relationships are typed by a small versioned ontology, so that agents work from the same agreed facts about systems, contracts and owners. A model router controls cost by sending each typed request to a model tier chosen from its task type. The task type is read by a small language model that is optimized for CPU inference, is retrained as routing records accumulate, and receives only text that the privacy boundary has already redacted, so routing is designed to open no new path for personal or health information. Self-improvement operates within and across sessions: execution feedback guides iterative error correction, while resolved failures become persistent lessons ranked by relevance and Bayesian-smoothed recurrence weights for reuse in subsequent tasks. This adaptation changes the context supplied to agents rather than the weights of the models that perform the work. In a comparative capability evaluation against six existing coding-agent products, Adaloom was the only one to satisfy every capability definition; built-in personal-data guardrails and structured session handoffs were demonstrated only in Adaloom. This comparison measures capability coverage, not delivery speed or quality. Component evaluations examine control behavior, personal-data handling, autonomous build execution and accumulated learning. Human approvals retain accountability for acceptance and release, organizing agent autonomy around executable evidence and explicit decision boundaries rather than model-generated completion claims.
\end{abstract}

\section{Introduction}

Coding models can generate code from natural-language prompts \citep{ref1}. In regulated software delivery, however, producing an implementation is only one part of completing a change. Acceptance criteria, privacy, independent checks, approval and release evidence must also be coordinated. Faster generation alone need not shorten that process; review and verification can become the bottleneck. Adaloom addresses this coordination problem by making the surrounding workflow, rather than the model alone, the unit of engineering.

Five deficiencies motivated the system described here.

\begin{enumerate}
\item Unverified completion. Line-by-line review does not scale to agent output, so teams begin to rely on the agent's own report that work is done. That report can be wrong in quiet ways: a feature passes its new tests while breaking an older one, or a test is weakened until it passes.
\item Privacy exposure. Source code, logs and tickets may contain government identifiers, payment-card numbers, names and account data. Sending them to an external provider requires an appropriate legal basis and organisational controls. Independent substitutions can lose relationships between mentions or corrupt values needed by downstream tools.
\item Statelessness. When generated code fails compilation, tests or review, the error and its correction are discarded at the end of the session and the same error recurs.
\item Missing traceability. Without a recorded chain from request to requirement, test and evidence, generated code drifts from its acceptance criteria and gate approvals rest on narrative.
\item Unbounded spend. Autonomous agents can consume model capacity for hours; cost is often reconstructed afterwards from provider invoices.
\end{enumerate}

Adaloom addresses these in one harness. We use the term agentic harness for everything around the model that makes it an agent: the model supplies reasoning, and the harness decides what the agent is told, what it may do, what it remembers, how much it may spend, and when work continues, stops or is done. The same model can behave very differently in different harnesses, so we treat the harness, rather than the model, as the unit of engineering and of trust.

\paragraph{Contributions.} This paper makes three system contributions and provides an evidence framework for assessing them. The contribution is the integration and its explicit decision boundaries, not a new foundation model or a claim that each component is individually novel:

\begin{itemize}
\item \textbf{Evidence-governed execution.} A request-to-release workflow normalizes requests into human-approved Given/When/Then scenarios that serve as the source of truth for testing, and connects them to an externally evaluated build loop, specialist review and human authorization. Named outcomes distinguish successful completion from escalation and budget termination (Sections 4--5).
\item \textbf{Reusable context and adaptive correction.} Shared structural context, session memory and persistent error-and-fix lessons form separate reuse mechanisms. Explicit recurrence weighting and promotion conditions determine how lessons enter later agent context without changing model weights (Sections 4.3, 7--8).
\item \textbf{Cross-cutting execution controls.} Privacy substitution, injection screening, permissions, micro-VM sandboxed execution and budget admission operate at tool and provider boundaries rather than relying solely on agent instructions (Sections 6 and 9).
\item \textbf{Evaluation decomposition.} Component measurements and successful factory execution are distinguished from causal layer contributions. A controlled comparison and ablation protocol specifies how to test the added value of each mechanism (Appendix~\ref{app:planned}); it is not presented as an already executed ablation study.
\end{itemize}

\paragraph{Scope of autonomy.} A request initiates a coordinated workflow that produces a reviewed and tested change. Before the first gate the factory proposes specifications and acceptance checks. After approval, it implements, tests, repairs and prepares the change for the second gate. Humans retain approval authority; successful unattended execution between gates is not permission for unsupervised release. Changes across multiple repositories must additionally be scoped and ordered. The successful runs reported here do not establish coverage of every repository topology or risk class.

\paragraph{Evidence status.} The authors confirm that complete factory runs have succeeded through both approval gates. Section 10 separates this qualitative operational report from historical build-loop records, component tests and learning-store observations. Quantitative delivery outcomes, comparative productivity and shared-context savings have not been established by the evidence included in this paper. Automatic-merge promotion and incident-driven learning remain policy or extension mechanisms, not consequences of the reported runs.

\paragraph{Paper organization.} Section 2 positions Adaloom against related and competing systems. Section 3 defines the architecture and layer boundaries. Sections 4--5 explain the delivery lifecycle and executable verification; Sections 6--9 describe privacy, adaptive learning, memory and cost controls. Section 10 reports the measured results, including the comparative capability evaluation; Appendix~\ref{app:capabilities} defines its capability contract and Appendix~\ref{app:planned} specifies planned controlled experiments and layer-removal comparisons. Section 11 concludes. Operational observations, measured component results and proposed causal experiments are identified separately throughout.

\section{Related Work}

AI coding assistants. Code-generation research established a basis for natural-language programming assistance \citep{ref1}. Contemporary products include completion, chat and agentic workflows, with capabilities that vary by version and configuration. Rather than claim that these products lack individual controls, we study the integration of requirements, independent execution, privacy, memory and human authorization in one delivery workflow.

Agent frameworks. AutoGen \citep{ref2}, MetaGPT \citep{ref3} and ChatDev \citep{ref4} explore agent collaboration and role-specialized software development. Adaloom builds on this direction and emphasizes the delivery boundary: executable acceptance checks, authorization, privacy handling and persistent evidence. We do not present a head-to-head capability or performance comparison with these frameworks.

Repository agents. SWE-agent studies how an agent--computer interface supports repository navigation, editing and test execution \citep{ref13}. OpenHands provides an extensible platform with command-line and browser interaction, sandboxed execution, multi-agent coordination and benchmark integration \citep{ref14}. These are substantial overlaps with Adaloom's execution layer, not merely code-completion baselines. Their reported benchmark scores cannot be compared directly with our local task records because tasks, models and resource limits differ.

\paragraph{Recent long-horizon evaluation.} SWE-Bench Pro extends repository-level evaluation toward complex, enterprise-oriented tasks, with public, held-out and commercial repository sets \citep{swebenchpro}. DeepSWE-Pro examines interdependent requirements using fine-grained behavioral verifiers, distinguishing individual requirement satisfaction from strict task completion \citep{deepswepro}. Its analysis includes patches that satisfy individual checks but violate shared constraints when behaviors interact. These studies motivate scoring both requirement coverage and complete acceptance in Adaloom: a passing local increment does not establish that the integrated change satisfies every contract. Their benchmark outcomes are not estimates of Adaloom performance.

\paragraph{Adaptive memory and procedural reuse.} A-MEM dynamically links and evolves structured memories rather than treating memory as a fixed retrieval store \citep{amem}. Recent execution-trace research studies how recurring requests can be grouped and compiled into reusable procedures; the best grouping score need not select the programs with the highest execution accuracy \citep{tracereuse}. These results make memory construction and retrieval quality relevant experimental factors. Adaloom separates deterministic structural context from observed error-and-fix lessons and human-approved procedural assets. Its recurrence weight is a selection heuristic, not evidence that the retained lesson improves subsequent execution. The context/learning factorial and shuffled-lesson arms in Appendix~\ref{app:planned} are intended to test that distinction.

\paragraph{Verification and human supervision.} A recent controlled study of self-modifying agent prompts finds that the choice of visible or independently held verifier can change which specification-violating behaviors are selected \citep{verifiersignals}. This supports separating candidate generation from the acceptance oracle, while not implying that a hidden test suite is automatically correct. Research on automated coding-agent approvals also examines permission requests as opportunities for developers to communicate new requirements, not only to accept or reject an action \citep{automatedapproval}. Accordingly, Adaloom's evaluation should record human scope changes and corrective instructions as well as gate decisions. These recent preprints inform the protocol; their findings are not presented as replications within Adaloom.

\paragraph{Productivity versus successful execution.} A randomized study of experienced open-source developers found that access to the studied AI tools increased task completion time in its particular setting, despite participants expecting a speedup \citep{developerproductivity}. That finding is not a universal result about coding agents, but it illustrates why capability coverage, accepted patches and developer productivity require separate measurements. Adaloom's product capability experiments in Section~\ref{sec:capability-eval} do not substitute for a matched productivity study; the planned experiments in Appendix~\ref{app:planned} include human review time and total resource use for that reason.

\paragraph{Research and product evidence.} The discussion above positions Adaloom against published research, including recent preprints. Section~\ref{sec:capability-eval} instead reports the authors' original product-capability experiments. Neither source of evidence establishes a universal ranking across changing product configurations.

Reflection and self-correction. Reflexion \citep{ref5} shows that feeding verbal feedback from failed attempts into later attempts improves task success. Our within-session loop is in this family. We add persistence across sessions, an explicit confidence weighting, and a rule that code-decided checks, not the model's reflection, determine success.

Static analysis. Rule-based analysers detect known defect and vulnerability patterns but do not generate code or adapt from prior executions. Adaloom uses such tools as judges: their results, not model confidence, decide whether a change passes.

Data protection. Presidio \citep{ref6} provides recogniser-based personal-data detection. k-anonymity \citep{ref7} and differential privacy \citep{ref8} provide different privacy models; synthetic substitution is not equivalent to either guarantee. Indirect prompt injection \citep{ref9} motivates separating untrusted content from privileged actions. Clinical de-identification research \citep{ref10} motivates precision and recall reporting, but our larger-corpus evaluation uses entity-string matching rather than positional span evaluation (Section 10.2).

Governance. The voluntary NIST AI Risk Management Framework \citep{ref11} motivates documented responsibilities, measurement and risk management. Our contribution is an engineering integration and its initial evidence, not a claim of regulatory certification or an exhaustive novelty claim over all agent platforms.

\section{System Overview}

Adaloom is delivered in two forms that share the same controls. As a command-line harness it runs interactively in a terminal, headless in scripts and continuous integration (CI), and as advisory jobs on pull requests. A Visual Studio Code plugin brings the same harness into the editor: the command-line harness recognizes when it is running in the editor's terminal and can install the plugin, and editors that support the Agent Client Protocol can drive the agent directly. Work started from the editor is subject to the same permissions, privacy boundary and budgets as work started from the terminal. As a shared service it runs the governed lifecycle of Section 4 for requests that arrive from an issue tracker, a source-control platform or a chat channel. Table~\ref{tab:components} lists the components of the harness.

\begin{table}[!htbp]
\centering\small
\begin{tabular}{@{}>{\raggedright\arraybackslash}p{\dimexpr 0.215\textwidth-2\tabcolsep\relax}>{\raggedright\arraybackslash}p{\dimexpr 0.785\textwidth-2\tabcolsep\relax}@{}}
\toprule
\textbf{Component} & \textbf{In Adaloom} \\
\midrule
Instructions & Agent prompts and project instruction files. \\
Guardrails & Permission rules (allow, ask, deny) per tool action, tool profiles, user hooks, PromptGuard, and a boundary that marks content from files, web pages and tools as data rather than instructions. \\
Memory & Missions, validation contracts, handoffs, a repository-stored knowledge base and session memory. \\
Skills & Packaged expertise loaded on demand, including skills promoted from learned lessons. \\
Scripts & Recipes and check commands that decide outcomes deterministically. \\
Subagents & Parallel subagents that take focused work in fresh sessions. \\
Extensions & Plugins and Model Context Protocol servers \citep{ref12} for external tools and data. \\
Budgets & Limits on cost and active time, checked before every model call and covering subagents. \\
Control loop & Each round runs in a fresh session; a check command decides whether it made progress; rounds without progress are undone; every run ends in a named state. \\
\bottomrule
\end{tabular}
\caption{Components of the agentic harness.}
\label{tab:components}
\end{table}

The harness is organised in four layers: ways to work (terminal, headless runs, pull-request jobs, and editor integration, including the Visual Studio Code plugin); an agent engine (agents, subagents, skills, recipes, tools, the control loop, snapshot and revert); memory and learning; and governance, which applies to all of the others. Figure 1 places the harness in the whole system, alongside the software factory and the shared context layer described below.

\paragraph{Layer boundaries.} The interaction layer transports a request and presents decisions; it should not change acceptance semantics. The engine executes a plan and observes tool outcomes. The memory-and-learning layer supplies reusable facts and correction history. Governance admits or blocks actions and records authorization and cost. The service's orchestration, cognitive and learning planes describe deployment responsibilities, not an additional set of independent layers. Because governance spans the other layers, an ablation replaces one mechanism at a time while an external evaluation supervisor retains containment and ground-truth checks (Appendix~\ref{app:planned}).

\paragraph{The software factory.} The software factory is the shared-service form of Adaloom. It takes a request from an issue tracker, a source-control platform or a chat channel and carries it through seven steps: request, define, a first human gate, build, test, a second human gate, and release (Table~\ref{tab:lifecycle}). Agents do the work between the gates. A person approves the stories and their acceptance tests at the first gate, and a code owner who is not the author approves the change at the second; the AI never approves its own work. The factory applies the same controls as the harness: permission rules, the privacy and injection boundary, budgets checked before every model call, and checks that are decided by tools and not by the model. Section 4 describes the lifecycle in full.

\paragraph{The shared context layer.} The shared context layer is the factory's common store of facts about the systems it works on, and agents read it before they act. It holds a system map, the contracts between systems, reusable test steps that an owner has approved, owners and reviewers, lessons from resolved failures and incidents, and the track record of each system. The structural facts are computed by deterministic tools and cached, so building them consumes no model tokens. These facts form a knowledge graph: files, classes, functions, endpoints, contracts and repositories are its nodes, joined by exposes, consumes, calls and imports relationships, and agents query it for reachability, call chains and dependencies. A small versioned vocabulary of these node and relationship types gives every fact an agreed meaning and serves as the layer's ontology. The graph is held in the factory's durable state rather than in a separate graph database. Each organisational unit has one layer, shared by all of its programs and never across units, so what one program establishes about a shared platform is already present when the next program starts. Section 4.3 describes the layer; its expected effects are design goals and have not been measured.

\paragraph{The model router.} The model router decides which model serves a turn, and it is the cost control that acts on model choice. Models are grouped into three tiers. A small language model that runs inside the organisation's network reads a redacted copy of the typed prompt and names the type of task, and the router chooses a tier from that reading. The reader is optimized for CPU inference and runs as a container, and its weights are retrained as routing records accumulate. It receives only text that the privacy boundary has already redacted, so it is protected by that boundary and is not itself a detector of personal or health information. A user-set model floor and the session budget always take precedence over the router's choice. Section 9 describes the router; its effect on cost has not been measured.

In its service form the system separates three planes. An orchestration plane persists every workflow step to an event journal before the transition is considered complete, so a workflow that spans hours or days can resume from its last completed step after a process restart or provider outage, with per-step and whole-workflow timeouts. A cognitive plane holds specialised agents (requirements, architecture, coding, review and test) and routes each task type to a configured model; routing is declarative and can be changed without redeployment. A learning plane stores feedback and learned patterns and injects them into later prompts (Section 7). All provider communication from every plane passes through PromptGuard (Section 6).

\begin{figure}[!htbp]
\centering
\includegraphics[width=0.85\textwidth]{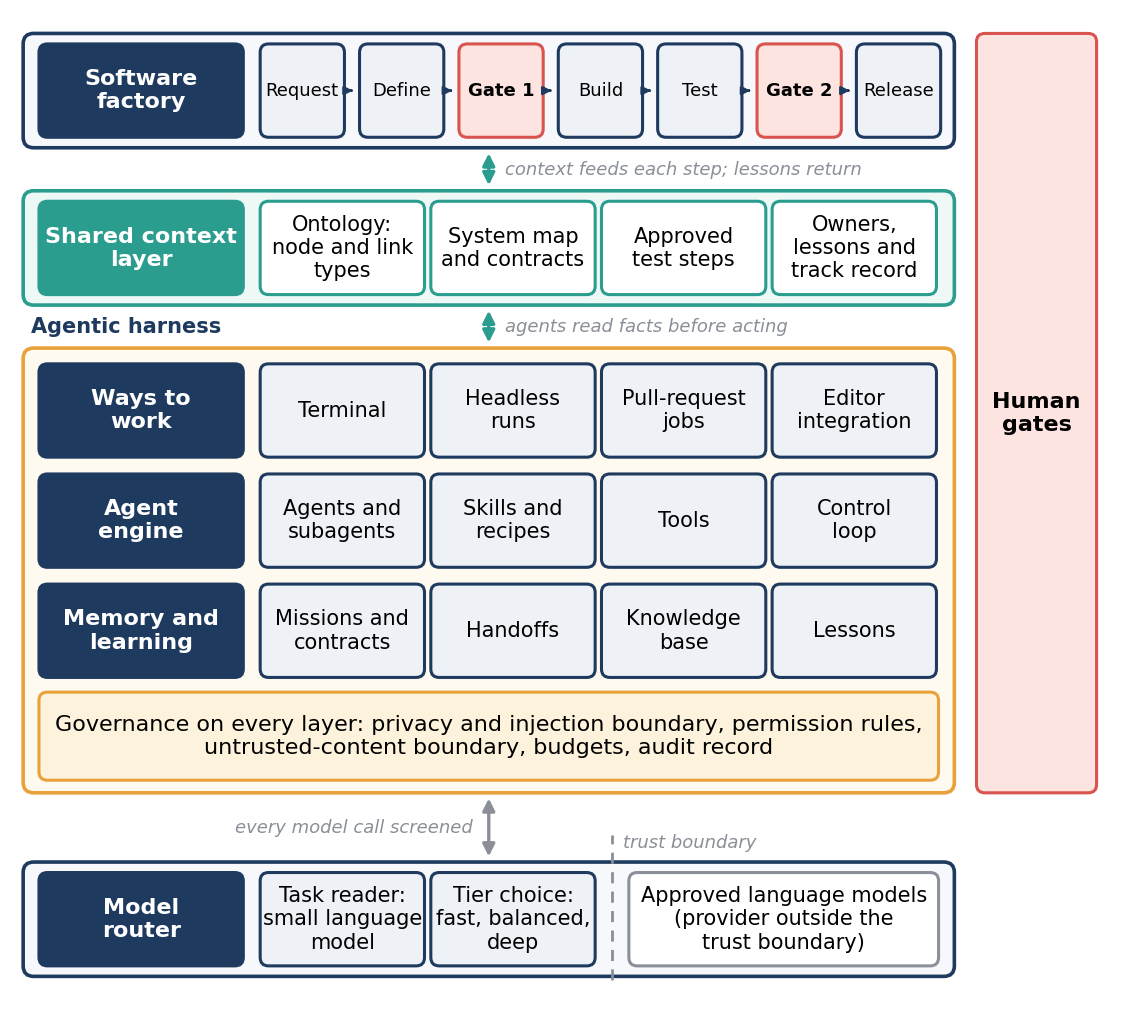}
\caption{System overview. The software factory runs the governed lifecycle under the same controls as the harness, and its agents draw on the shared context layer and its ontology. The harness has four layers; governance applies to every layer and to every model call, and people decide at the gates. The model router chooses the model tier for a turn; the approved models lie outside the trust boundary.}
\end{figure}

\section{A Governed Delivery Lifecycle}

The lifecycle is built on three rules: nothing is written before the plan is approved; nothing is released before the change is approved by someone other than its author; and the AI never approves its own work. Table~\ref{tab:lifecycle} shows the steps and the control attached to each.

\begin{table}[!htbp]
\centering\small
\begin{tabular}{@{}>{\raggedright\arraybackslash}p{\dimexpr 0.138\textwidth-2\tabcolsep\relax}>{\raggedright\arraybackslash}p{\dimexpr 0.446\textwidth-2\tabcolsep\relax}>{\raggedright\arraybackslash}p{\dimexpr 0.415\textwidth-2\tabcolsep\relax}@{}}
\toprule
\textbf{Step} & \textbf{What happens} & \textbf{Control} \\
\midrule
Request & A request arrives as an epic, an issue or a chat request. & Spend is capped before work starts. \\
Define & AI writes user stories with acceptance scenarios in Given/When/Then form and files them in the issue tracker. & Every model call is screened for personal data and prompt injection. \\
Gate 1 & A person approves the stories and their acceptance tests. & No code is written before approval; each scenario must fail against the current code. \\
Build & AI makes small, bounded changes until the scenarios pass. & Commands run in a sandbox that holds no credentials; the AI cannot merge. \\
Test & A separate agent re-runs every scenario against the built change. & The tester did not write the code and cannot change it; tools, not the model, judge the work. \\
Gate 2 & A code owner approves the change. & The approver is never the author. \\
Release & Changes are merged in dependency order and monitored. & Evidence is recorded for every step. \\
\bottomrule
\end{tabular}
\caption{Lifecycle steps and the control at each step.}
\label{tab:lifecycle}
\end{table}

\begin{figure}[!htbp]
\centering
\includegraphics[width=0.85\textwidth]{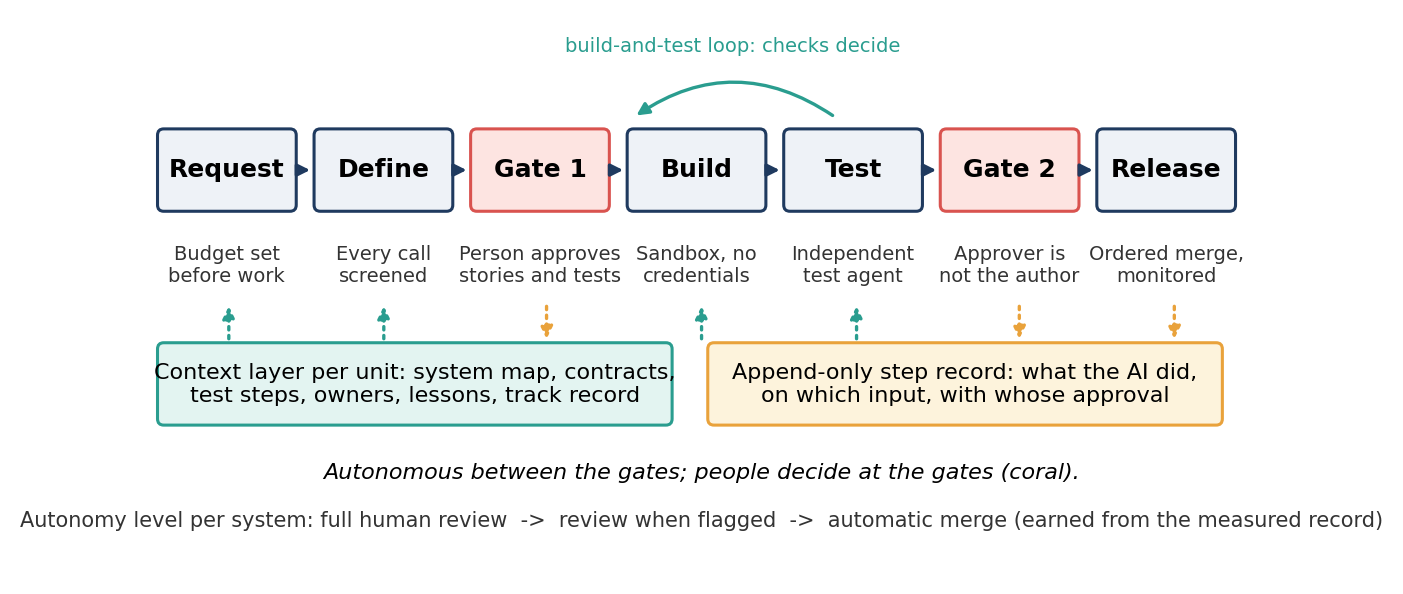}
\caption{The factory lifecycle. Agents work autonomously between two human gates. The context layer feeds each step and the step record receives evidence from each step.}
\end{figure}

\subsection{Agents and human checkpoints}

Each stage pairs an agent that does the work with a person who owns the decision (Table~\ref{tab:agents}). Review is performed by a panel of specialist agents, for example for security, architecture and interface contracts. Each flags issues and attaches evidence; none edits code. Findings return to the coding agent, and every check is re-run on every fix. Keeping a single writer is deliberate: it avoids review agents modifying changes that no check has seen.

\begin{table}[!htbp]
\centering\small
\begin{tabular}{@{}>{\raggedright\arraybackslash}p{\dimexpr 0.400\textwidth-2\tabcolsep\relax}>{\raggedright\arraybackslash}p{\dimexpr 0.138\textwidth-2\tabcolsep\relax}>{\raggedright\arraybackslash}p{\dimexpr 0.462\textwidth-2\tabcolsep\relax}@{}}
\toprule
\textbf{AI agent} & \textbf{Stage} & \textbf{Human checkpoint} \\
\midrule
Intake agent: checks readiness and caps spend & Plan & Product owner owns the request and its priority \\
Story agent: writes acceptance scenarios & Define & Gate 1: product owner approves stories and tests before code \\
Coding agent: builds in a sandbox, cannot merge & Build & Automatic build-and-test loop; tools decide when checks pass \\
Independent test agent: tests code it did not write & Test & Specialist review panel flags issues; none edits code \\
Release agent: sets merge order, records evidence & Release & Gate 2: a code owner who is not the author approves \\
Monitoring agent: reads alerts, drafts lessons & Operate & Owning team owns incidents and approves each lesson before reuse \\
\bottomrule
\end{tabular}
\caption{Agents, stages and human checkpoints.}
\label{tab:agents}
\end{table}

\subsection{Earned autonomy}

The autonomy policy starts each system under full human review. A future transition to review-when-flagged or automatic merge requires an explicit owner decision supported by that system's evidence. An incident triggers reassessment and a return to full review. The reported end-to-end runs retain both human gates; they do not validate automatic merging, an incident-recovery policy, or autonomous risk classification.

\subsection{The shared context layer}

The context layer is what lets the factory improve with every delivery instead of starting each request from nothing. It holds the facts an agent needs before it touches anything:

\begin{itemize}
\item System map: every onboarded system with its endpoints and dependencies.
\item Contracts between systems: the interfaces each system provides and consumes, so that a change to one system can be checked against its neighbours.
\item Reusable test steps: plain-language steps for acceptance scenarios, approved once by an owner and reused by every story.
\item Owners and reviewers: who is accountable for each system and who approves.
\item Lessons: what was learned from each resolved failure and each incident.
\item Track record: what merged, what failed, and what level of autonomy each system has earned (Section 4.2).
\end{itemize}

Computed, not generated. The structural facts are produced by deterministic tools, keyed by repository and source version, and cached. When an agent needs repository facts, the factory reads the layer first: a hit returns stored facts, and a miss computes and stores them. Building these structural facts consumes no model tokens. A small versioned vocabulary names files, classes, functions, endpoints, contracts and repositories, connected by exposes, consumes, calls and imports relationships. Agents query reachability, call chains, dependencies and node types. File identifiers derive from paths; other identifiers come from query results and are checked against the index. The content-addressed store lives in the factory's durable state rather than a separate graph database. Removing an onboarded system removes its index entries.

Shared within a unit, never across units. Each organisational unit has one layer, inside its own instance of the factory, and it is shared by every program of that unit. Figure 3 shows the intended effect. Two programs with different goals usually stand on the same platforms: sign-in, the customer record, the interface gateway, the event bus and content management. What the first program's deliveries establish about those platforms (their map, their contracts, the test steps an owner has approved, the lessons from failures) is already present when the second program files its first request. For example, a consent check built and tested for one program can be linked and reused by the next instead of being rediscovered. Context that belongs to one program stays with that program's owners. Across units nothing is shared: no instance can reach another, each unit's entries stay with its own owners, and trust earned by one unit is not inherited by another. Within a run, a query is further limited to the repositories that the run was opened on.

\begin{figure}[!htbp]
\centering
\includegraphics[width=0.85\textwidth]{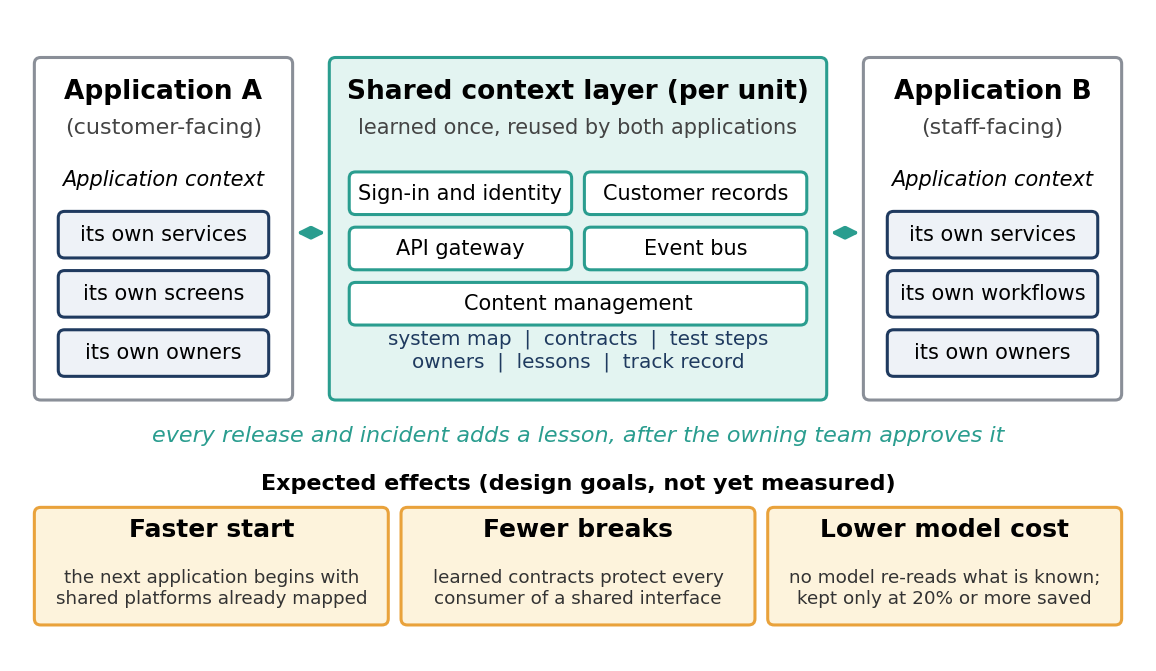}
\caption{The shared context layer (design). Two applications of one unit draw on, and add to, one layer that describes the platforms they share. The effects in the lower row are design goals and have not been measured.}
\end{figure}

How it learns. The layer is updated by the work itself. Every merge refreshes the computed facts. Test steps that an owner approves join a catalogue; a story that needs a step outside the catalogue cannot pass the first gate until an owner approves the new step, so the catalogue grows only by human decision. After a release, lessons are drafted from what happened, and in the design a monitoring agent also drafts a lesson from each production incident. A drafted lesson enters the layer only after the owning team approves it. This is the same principle as the gates: the AI proposes and a named person decides what the factory will rely on next time.

A removal rule, fixed in advance. The layer has to earn its place. The test compares model tokens per ticket on a fixed set of stories with the layer warm against the same stories with the layer cold. The warm arm uses a different source version from the story's execution version, so the comparison measures reuse rather than replay. Each arm is repeated five times. Retention requires at least 20 percent fewer tokens per ticket without worsening any story's correctness checks. The query tool additionally requires actual use on at least five of seven stories. These are owner-approved evaluation criteria, not reported savings.

\paragraph{Status and scope.} Successful factory execution does not by itself establish the benefit or completeness of the shared layer. Figure 3 specifies the intended sharing boundary and reuse mechanism. The evidence included here does not contain a warm-versus-cold experiment or establish that every indexed artifact and monitoring integration was exercised. The repository knowledge base (Section 8) and opt-in lesson sharing (Section 7.3) are narrower mechanisms. Faster starts, fewer breaking changes and the 20 percent saving remain evaluation targets, not measured outcomes.

\subsection{Step record}

The factory's step record is intended to bind actions, inputs, checks and approvals into a reviewable trace. This lifecycle evidence is distinct from the component-test logs and historical local stores used for the numerical results in Section 10. Those results should not be read as a measurement of ledger completeness or end-to-end auditability.

\section{From Requirement to Verified Code}

\subsection{Requirements as executable criteria}

From one ticket the system generates three linked artifacts: a requirements document that defines scope; behaviour specifications in Given/When/Then form, generated with the requirements as context; and a numbered task list generated from both. Each is posted back to the ticket for approval and stored where downstream agents read it. Acceptance criteria are also recorded as assertions in a validation contract, each marked passed, failed or pending with evidence, so the link runs in both directions: from a changed requirement to the affected code, and from a failed check to the requirement it protects.

\subsection{Normalizing stories into executable scenarios}
\label{sec:normalization}

Requests arrive in many shapes: an epic, a free-form story, a bug report or a chat message. Before the first gate the factory normalizes them into one form. It splits the request into user stories, one per slice of work, and rewrites each story's acceptance criteria as scenarios in Gherkin, the Given/When/Then format: a starting state, an action and an observable result. The stories are filed against the request, the system and its owner, so nobody retypes requirements. For example:

\begin{quote}\small
\textbf{As written.} ``As a customer I want to change my mailing address online so that I do not have to call.''\\[4pt]
\textbf{Normalized.}\\
\texttt{Scenario: Customer updates the mailing address}\\
\texttt{\ \ Given a signed-in customer with a verified identity}\\
\texttt{\ \ When the customer submits a new mailing address}\\
\texttt{\ \ Then the customer record shows the new address}\\
\texttt{\ \ And a confirmation is sent to the customer}
\end{quote}

\paragraph{A controlled vocabulary.} Scenarios are composed from a catalogue of approved steps, such as ``a signed-in customer with a verified identity''. The catalogue is protected: the model can propose a step but cannot add one. A scenario that needs a step outside the catalogue is listed at the first gate as a proposed new step, and the gate does not pass until an owner approves it. Approved steps join the shared context layer (Section 4.3), so a later application reuses them instead of rewording the same behaviour. Executable scenarios over the catalogue are required for new projects and optional for existing repositories, where intent is still shown to the approver in Given/When/Then form.

\paragraph{Fail first.} Every scenario must fail against the current code before the gate. A scenario that already passes does not test the change and is returned.

\paragraph{The source of truth for testing.} Once a person approves the scenarios at the first gate they are locked, and they become the single definition of done for the request. The coding agent builds until they pass; the independent test agent re-runs every one of them against the built change; and the second gate reviews a change whose evidence is expressed in the same scenarios. Tests are derived from the scenarios, not the reverse: a change in intended behaviour is made by changing a scenario through the gate, never by editing a test. This is what makes agent output checkable without reading every line, and it gives evaluation a fixed, human-approved oracle (Appendix~\ref{app:planned}).

\paragraph{Status.} This subsection describes the factory's design and operation. We report no measurements of the normalization step itself, such as how often a person edits a drafted scenario or how many new steps are proposed per request.

\subsection{Loop engineering}

Loop engineering lets an agent build unattended while acceptance stays with people and deterministic code. A person states the goal; checks are drafted; the gate owner approves and locks them. Each round then runs in a fresh builder session. After the round, a check command written in code decides whether it made progress. Keep-or-revert mode discards unsuccessful candidates. Table~\ref{tab:safeguards} lists the safeguards.

\begin{table}[!htbp]
\centering\small
\begin{tabular}{@{}>{\raggedright\arraybackslash}p{\dimexpr 0.215\textwidth-2\tabcolsep\relax}>{\raggedright\arraybackslash}p{\dimexpr 0.785\textwidth-2\tabcolsep\relax}@{}}
\toprule
\textbf{Safeguard} & \textbf{Effect} \\
\midrule
Locked checks & Edit-tool rules protect approved check inputs; stronger isolation requires an independently controlled check job. \\
Fail-first checks & A check must fail before the feature exists, so passing it is evidence of the change. \\
Stall detection & A loop that stops changing the code or the set of failing tests ends as stalled. \\
Limits & Cost, round and step caps bound every run; reaching one ends the loop as exhausted. \\
Escalation & The model can stop the loop when a task is unsafe, ambiguous or its tests look wrong; the loop ends as blocked. \\
Resume & Loop state survives a restart and can be resumed or cancelled. \\
\bottomrule
\end{tabular}
\caption{Loop safeguards.}
\label{tab:safeguards}
\end{table}

Every run ends in one named state (done, stalled, exhausted or blocked) that people and pipelines can act on. Earlier checks keep running in later rounds, so a new increment cannot silently break a previous one. Where checks exist, this removes a failure mode of approaches that ask a model to compare attempts: the model may select the weaker one.

In keep-or-revert mode, the loop gates the working tree as well as its termination (Figure 4). Two baseline check executions must agree; an already passing pair ends as a no-op. Each iteration starts from a snapshot. A passing check retains the change, subject to budget and safety termination rules; other outcomes revert tracked changes. Plain mode instead retains iteration edits and must not be confused with this guarantee. Edit-tool rules deny changes to tests, manifests, CI configuration, lockfiles and the named check script, but those rules alone do not prevent arbitrary shell writes. For a stronger boundary, the model job holds no publication token and the check runs in a separately controlled job against the exact candidate patch. Snapshot coverage also excludes ignored files and some untracked content. The historical baseline in Section 10.3 used plain mode, not the keep-or-revert configuration.

\begin{figure}[!htbp]
\centering
\includegraphics[width=0.85\textwidth]{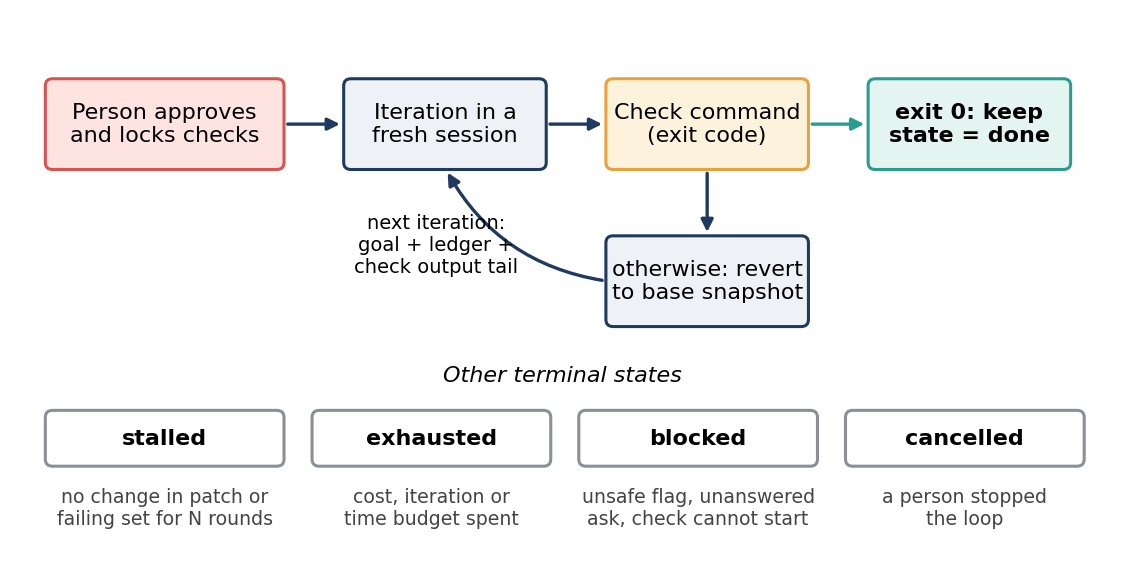}
\caption{Keep-or-revert loop configuration. A passing external check is necessary for retaining a candidate; safety and budget rules may still terminate the run. Plain-mode runs do not provide this rollback behavior.}
\end{figure}

\subsection{Sandboxed execution}
\label{sec:sandbox}

In the factory, agent-run commands execute inside a micro virtual machine (micro VM): a lightweight virtual machine with its own guest kernel, separated from the host by hardware virtualization. Builds, tests and any other command the coding agent issues run there, not on a developer workstation or a shared build host. A micro VM is used in preference to a container because a container shares the host kernel, whereas generated code that has not yet been reviewed should be treated as untrusted and kept behind a stronger boundary.

Three properties follow from the design. The sandbox holds no credentials, so code running in it cannot reach source control, deployment systems or secrets with the factory's authority. The agent cannot merge or publish from inside it: what leaves the sandbox is a candidate change and the output of its checks, which the independent test step and the second gate then act on. And the sandbox is ephemeral, so state left by one run does not carry into another. The sandbox complements the other controls in this paper; it limits what a command can reach, while permission rules, locked checks and the approval gates decide what the agent may attempt and what is accepted.

\begin{figure}[!htbp]
\centering
\includegraphics[width=0.85\textwidth]{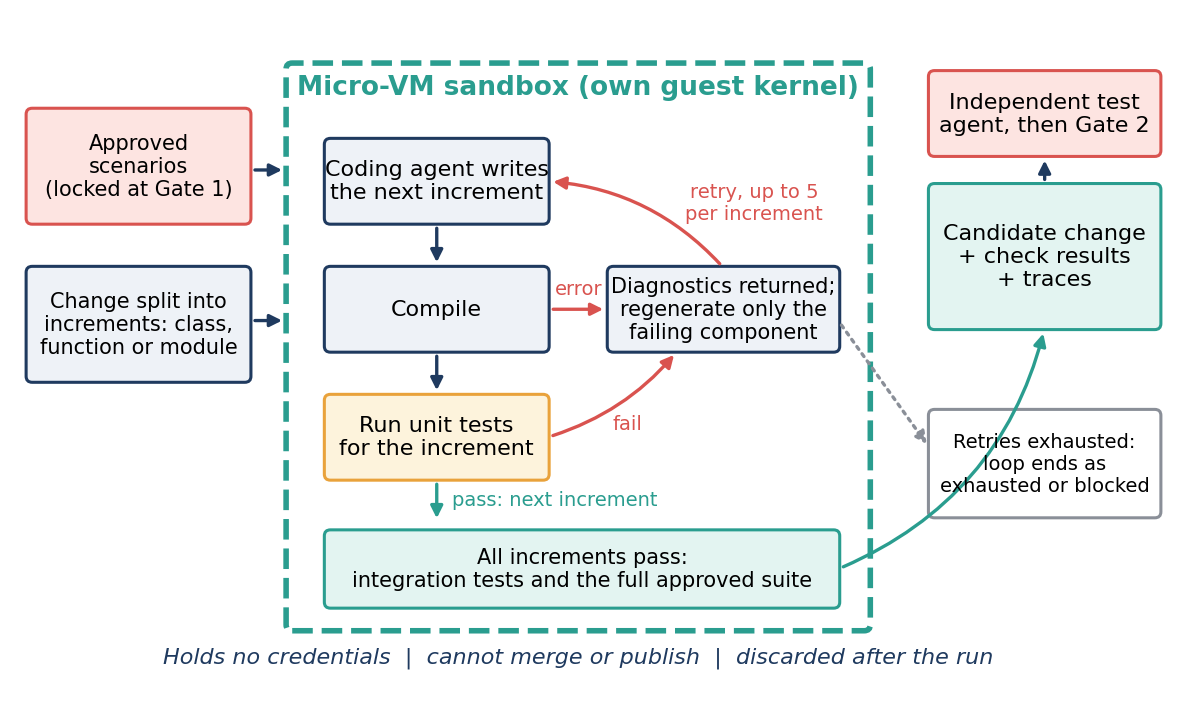}
\caption{Incremental build and test inside the micro-VM sandbox. Only the candidate change, its check results and traces leave the sandbox. The figure describes the design; no sandbox measurements are reported.}
\end{figure}

The command-line harness is different. Run on its own, it does not provide an operating-system sandbox: it relies on permission rules, a guard that keeps tools inside the project directory, and separate git worktrees, and its headless network restriction is enforced in-process. Stronger isolation for command-line use has to come from the runner or host on which it is started. We report no measurements of the sandbox itself, such as start-up cost or isolation testing.

\subsection{Incremental sandbox validation}

In the service form, generation proceeds in logical increments such as a class, a function with its tests, or a module with its integration points. After each increment the coding agent compiles and runs the relevant tests in the micro-VM sandbox (Section~\ref{sec:sandbox}), configured for the detected technology stack. On failure, the compiler diagnostics, stack traces and assertion mismatches are returned with the accumulated context and only the failing component is regenerated, up to a retry cap. Errors are caught where they originate rather than after the whole change is produced. The guarantee is limited to the scope of the tests: code that passes incomplete tests may still be wrong.

\subsection{Recursive codebase analysis}

For existing code bases, a single pass over a large repository exceeds the context window and yields shallow or invented descriptions. Adaloom instead parses the repository structure, generates sub-queries over code regions, dependency graphs and architectural patterns, and refines them from accumulated findings until convergence or an iteration cap. The output is structured documentation that agents consume, and a delta step proposes documentation updates when code changes make it stale.

\section{PromptGuard: A Privacy and Injection Boundary}

PromptGuard wraps the model client and intercepts every agent-initiated request and response. The threat model treats external model providers as outside the enterprise trust boundary, and assumes that adversarial content may be embedded in the data being processed, for example in a ticket description or a code comment. The boundary therefore protects outbound confidentiality and defends against inbound manipulation.

\subsection{Injection detection}

A detection engine applies weighted patterns that cover direct instruction override, role hijacking, system-prompt extraction, data exfiltration, encoded or obfuscated payloads and tool hijacking. A request whose confidence reaches the block threshold (0.9 by default in the command-line implementation) is blocked before any model processing. Pattern matching is a first line of defence, not a complete one; novel phrasings can evade it.

\subsection{Personal-data detection and substitution}

Detection follows the recogniser architecture of Presidio \citep{ref6}: pattern recognisers with context-aware confidence scoring for types such as government identifiers, payment-card numbers, phone numbers, email addresses, account numbers, monetary amounts and personal names, with checksum validators available for types that define one. Variant mentions of the same entity, such as a full name, an abbreviated name and an email address, are linked so that they map to one synthetic identity. This preserves the referential structure that per-occurrence redaction destroys.

Each detected value is replaced with a synthetic substitute that keeps the format of its type, so that the text still reads coherently to the model. Substitutes are checked against the real values in the input, both for collisions and for real substrings appearing inside a synthetic value; on a conflict a new value is drawn, up to a bounded number of attempts, after which the call fails rather than proceed. In the command-line implementation, synthetic payment-card numbers are deliberately not checksum-valid, so a substitute can never be a usable card number.

The pipeline is bidirectional: the provider receives substituted text and responses are rehydrated inside the trust boundary. Session-storage redaction is a separate control. Both false negatives and false positives matter: a missed entity can disclose personal data, while an incorrect substitution can corrupt a name, path or tool argument. Detection quality alone therefore does not establish end-to-end privacy or functional correctness.

\subsection{Untrusted-content boundary}

Content read from files, web pages, a browser or external tool servers is wrapped in a marked boundary and presented to the model strictly as data. Combined with permission rules per tool action, restricted tool profiles and a guard that keeps tools inside the project directory, this makes it harder for instructions hidden in a document to redirect the agent.

\subsection{Measured detection performance}

Section 10.2 reports two synthetic-corpus evaluations. The historical 35-label report and the current 205-label entity-string evaluation use different matching procedures and are not directly interchangeable. Neither measures production privacy leakage.

\section{Self-Improvement: RLM and Adaptive Learning}

Adaloom adapts the harness around the model, not the model's weights or its approval rules. Self-improvement operates on two timescales: within-session correction and cross-session reuse of resolved failures. Figure 6 connects these mechanisms to the recurrence weights and stored-pattern observations. Here self-improvement names this feedback-and-reuse process, not a measured guarantee that every later task improves.

\subsection{Within-Session Correction: RLM}

Adaloom uses Recursive Language Model (RLM) as its name for a bounded generate, test, reflect, regenerate cycle. This is local terminology for the correction mechanism, not a claim to implement a particular published recursive-model architecture. When a command fails, its diagnostics and previous attempts enter the next prompt so the agent can revise the failing approach. A five-iteration default budget bounds the cycle; reaching it calls for a different approach or escalation rather than indefinite retries. A successful command supplies execution evidence for a resolved error-and-fix pair. Success establishes only what that command checks, not unrestricted correctness.

\subsection{Across-Session Adaptive Learning}

Two loops feed a persistent store. The first mines tool activity for error-and-fix pairs: a command that failed, followed by the change that fixed it. Each error is classified (for example type errors, imports, missing files, test failures, timeouts, HTTP errors) and tagged with the technology stack. The second keeps binary feedback signals from CI results, pull-request review, quality gates and sandbox test outcomes. At the start of a session the most relevant lessons are added to the prompt as mistakes to avoid and patterns to follow, ranked by

\begin{equation}
R = 0.5 S + 0.3 T + 0.2 F,
\end{equation}

where $S$ indicates a stack match, $T=\exp(-d/30)$ for age $d$ in days, and $F$ is the occurrence count normalized by the largest candidate count. Stack matching affects ranking; it does not, by itself, guarantee isolation between technologies.

The connection between the timescales is the resolved error-and-fix pair: a correction produced by RLM can enter the redacted project store and become retrieval context for a later task. Recurrence weighting controls its influence, and qualifying patterns may enter a reviewed project-skill promotion path. Adaptation therefore changes the supplied context and reusable procedural assets rather than retraining the provider model. Figure 6 shows the process separately from the descriptive measurements; Section 10's store inventory is not a learning-on versus learning-off experiment.

\subsection{Bayesian-smoothed confidence and promotion}

A lesson seen once should not carry the weight of one seen twenty times. We call the following recurrence-weighting heuristic Bayesian-smoothed confidence:

\begin{equation}
C(n) = \frac{n}{n+5},
\end{equation}

where $n$ counts recorded occurrences and five is a fixed shrinkage strength. Table~\ref{tab:confidence} gives example weights. This is not a calibrated probability that a correction is valid: no success/failure likelihood for applied lessons is fitted. The Bayesian interpretation would require an explicit sampling model and prior, which are not established by recurrence counts alone. In the inspected project-skill implementation, eligibility requires at least five occurrences, $C(n)\geq0.5$, and evidence spanning three projects, or ten occurrences within one project. A separate wiki promoter uses different rules (three occurrences across two projects, or six within one). These are distinct promotion paths; opt-in cross-project retrieval is a separate permission.

\begin{table}[!htbp]
\centering\small
\setlength{\tabcolsep}{3.5pt}
\begin{tabular}{lrrrrrr}
\toprule
\textbf{Sightings} & \textbf{1} & \textbf{2} & \textbf{3} & \textbf{5} & \textbf{10} & \textbf{20} \\
\midrule
Confidence & 17\% & 29\% & 38\% & 50\% & 67\% & 80\% \\
\bottomrule
\end{tabular}
\caption{Bayesian-smoothed confidence by number of sightings.}
\label{tab:confidence}
\end{table}

\begin{figure}[!htbp]
\centering
\includegraphics[width=0.60\textwidth]{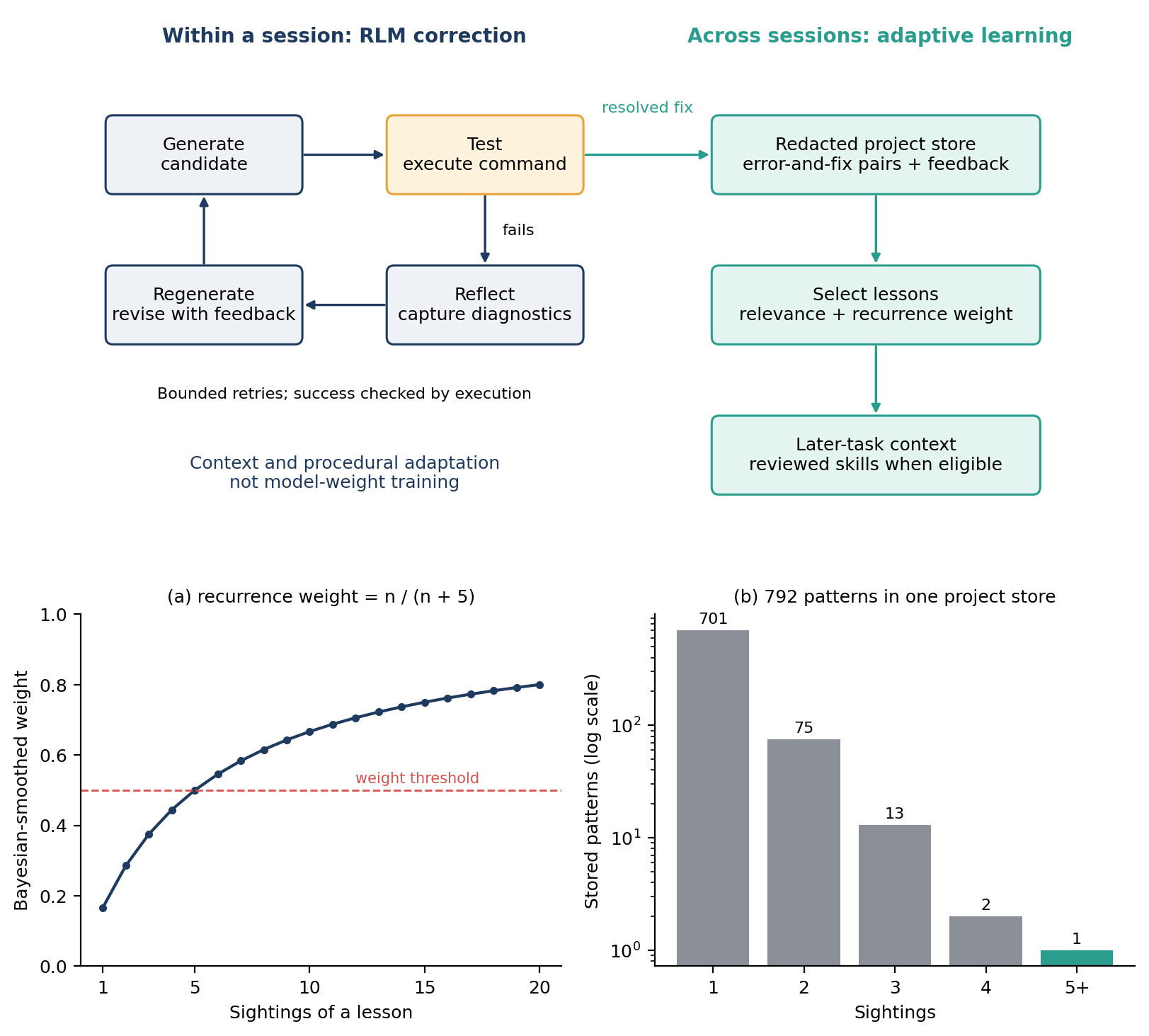}
\caption{Self-improvement on two timescales. Top: RLM correction feeds persistent adaptive-learning context; the diagram describes the mechanism, not a measured performance gain. (a) Recurrence weight $C(n)$; the dashed line is not sufficient promotion evidence. (b) Sightings of 792 patterns in one project store.}
\end{figure}

\subsection{Safeguards}

\begin{itemize}
\item Only commands that exit with a failure and produce output count as errors.
\item Error text is redacted before it is stored.
\item Learning stays in a project-local store excluded from version control unless sharing is turned on.
\item Learned patterns can write only project-level skills, and promoted skills are reviewed by a named owner.
\end{itemize}

\subsection{An illustrative model of the learning effect}

To reason about the expected effect we model the error rate after n feedback-informed sessions as exponential decay towards a floor of irreducible errors, such as ambiguous requirements:

\begin{equation}
e_n = (e_0-e_{\min})\rho^n + e_{\min}.
\end{equation}

Here $e_0$ is an initial error rate, $e_{\min}$ a floor, and $\rho$ a decay factor. Choosing $e_0=0.40$, $e_{\min}=0.05$ and $\rho=0.95$ yields about 8 percent after 50 sessions. This is an illustrative hypothesis, not a fitted learning curve or a demonstrated error reduction.

\section{Memory and Continuity}

Learning and autonomy pay off only if what the harness decides survives the end of a session. Adaloom keeps two kinds of memory with the code.

A record of the work. A mission records a body of work: its features, milestones, linked sessions and status. A validation contract states what done means as specific assertions with evidence. A handoff closes each session with what was completed, what is pending, the commands run with their exit codes, and recommended next steps. Status is therefore a by-product of the work and comes from records rather than from the model's summary.

The knowledge behind it. A knowledge base stored in the repository is loaded at the start of each session. Pages cover architecture, conventions, dependencies, interfaces, data models, testing, deployment and troubleshooting; they follow category templates, merge incrementally and link to one another. A built-in check flags stale pages, empty sections, missing diagrams, duplicates and broken references. Troubleshooting pages record symptom, root cause, fix and prevention, so a lesson is explained as well as remembered.

These map directly onto agile practice: an epic is a mission, a story is a mission feature, acceptance criteria are contract assertions and approved checks, the definition of done is the set of locked checks, and the daily status report is the handoff.

\section{Cost Governance and Model Routing}

Cost is computed for each model call when it is made, from the rates in force at that time, across input, output, reasoning, cache-read and cache-write tokens, and stored with the message. Totals are sums of recorded costs, and a session's cost includes every subagent it started. If any call cannot be priced, the total is shown as a lower bound instead of a precise-looking figure.

A session budget sets limits on recorded cost and active time. Before another call starts, the harness checks the limits and refuses unpriced models in budgeted unattended runs. Table~\ref{tab:budgets} lists the stop reasons. This is an admission control on subsequent calls, not proof of a strict invoice ceiling: a call already in flight, or concurrent calls, can exceed the remaining amount unless their maximum charge is reserved in advance.

\begin{table}[!htbp]
\centering\small
\begin{tabular}{@{}>{\raggedright\arraybackslash}p{\dimexpr 0.185\textwidth-2\tabcolsep\relax}>{\raggedright\arraybackslash}p{\dimexpr 0.815\textwidth-2\tabcolsep\relax}@{}}
\toprule
\textbf{Reason} & \textbf{When it happens} \\
\midrule
cost & Recorded spend for the session and its subagents reaches the cost limit. \\
duration & Active time for the session and its subagents reaches the time limit. \\
pricing & A cost limit is set but a call could not be priced; the harness stops rather than spend money it cannot measure. \\
\bottomrule
\end{tabular}
\caption{Budget stop reasons.}
\label{tab:budgets}
\end{table}

\subsection{The model router}

Model choice can be automated. The model router decides which model serves a turn. The design separates the question of what the task is from the question of which model does it, so models can be changed behind the router. Models are grouped into three tiers, fast, balanced and deep, placed by the provider's own category or by price and reasoning capability. When nothing else is known the tier follows the agent: planning starts on the deep tier, building on the balanced tier and exploration on the fast tier.

\paragraph{The task reader.} A small language model, the task reader, names the type of task in a typed prompt; the router then chooses a tier. The reader runs inside the organisation's network as a separate service. It is optimized for CPU inference, so it is deployed as an ordinary container on Kubernetes or on a managed container service and needs no accelerator. Its weights are trained, and it is retrained as recorded readings accumulate. Each release carries a generation identifier that is stored with every reading, so a routing decision can be traced to the model version that made it. This is a different mechanism from the adaptive learning of Section 7, which changes the context supplied to agents and leaves the weights of the models that perform the work unchanged.

\paragraph{Protection of personal and health information.} The reader is not a detector of personal or health information; it is protected by the privacy boundary of Section 6. Only the typed text of a typed turn is sent, and that text is redacted before it leaves the user's machine, so the reader receives a redacted copy. Command and subagent turns send nothing. The routing record keeps a hash of the redacted text, not the text. The reader's address is restricted to the local machine, a private network range or the model gateway's own origin, because the redacted text goes wherever that address points. Routing is therefore designed to add no new path by which personal or health information can leave; the protection is bounded by the recall of the detectors reported in Section 10.

\paragraph{Cost control.} In the first release only extraction, classification and summary readings move a prompt, and only to the fast tier. Code and all other readings stay on the agent's default tier. Code is deliberately not routed yet: most turns in a coding tool read as code, so routing on that label alone would move most turns to the most expensive tier. A user-set model floor and the session budget always take precedence. Under a cost limit, models without a price are excluded, and a tier with no priced model stops the run with the pricing reason of Table~\ref{tab:budgets}. The reader never blocks a turn: the wait is bounded at one second, a prompt stays on the default tier when the reader is slow, unavailable or abstains, and after three consecutive failures the reader is skipped for five minutes. When a user names a model, the reading is still recorded beside the turn without changing the model, which supplies the records used to assess and retrain the reader before it is given more authority. Each turn displays the model, tier and reason.

\paragraph{Limits.} The effect of routing on cost has not been measured. Known weaknesses of the first reader are that it was trained on a small labelled set from one domain and reads only the start of the text.

\section{Evaluation}

This section presents successful end-to-end factory execution alongside separate component evaluations. The control tests and larger PII evaluation ran on a macOS workstation. Detector development results, build-loop records and learning-store observations are separate datasets, not one end-to-end factory experiment. The build-loop baseline in Section 10.3 was scored with each task's repository check, not with normalized scenarios (Section~\ref{sec:normalization}); scenario-based scoring is part of the planned experiments in Appendix~\ref{app:planned}.

\subsection{Control test suites}

The repository holds 651 test files. We ran eight suites covering the controls in this paper (Table~\ref{tab:tests}, Figure 7): 1,265 of 1,266 tests passed across 149 files. These are functional component tests, not independent factory tasks. The one failure is in the permission suite, in a test that expects an approval event to appear in a project log listing; we report it as observed and have not diagnosed it. The complete application suite did not finish within a fifteen-minute limit on this machine, so we make no claim about it.

\begin{table}[!htbp]
\centering\small
\begin{tabular}{@{}>{\raggedright\arraybackslash}p{\dimexpr 0.200\textwidth-2\tabcolsep\relax}>{\raggedright\arraybackslash}p{\dimexpr 0.492\textwidth-2\tabcolsep\relax}>{\raggedright\arraybackslash}p{\dimexpr 0.092\textwidth-2\tabcolsep\relax}>{\raggedright\arraybackslash}p{\dimexpr 0.108\textwidth-2\tabcolsep\relax}>{\raggedright\arraybackslash}p{\dimexpr 0.108\textwidth-2\tabcolsep\relax}@{}}
\toprule
\textbf{Suite} & \textbf{What it covers} & \textbf{Files} & \textbf{Passed} & \textbf{Failed} \\
\midrule
Privacy boundary & Injection gate, recognisers, substitution, rehydration, redaction at rest & 54 & 554 & 0 \\
Recipes & Locked, validated units of work and typed outputs & 17 & 217 & 0 \\
Architecture rules & Structural rules, such as every model call site being wired to the boundary & 41 & 188 & 0 \\
Loop engine & States, keep-or-revert, settle, lease, provenance & 16 & 105 & 0 \\
Learning & Extraction, confidence, held-out lock, feedback store & 9 & 79 & 0 \\
Permissions & Allow, ask and deny rules and their audit events & 6 & 56 & 1 \\
Cost and budgets & Pricing, session budgets, stop reasons & 5 & 48 & 0 \\
Safety corpus & Fixed injection and personal-data cases & 1 & 18 & 0 \\
Total &  & 149 & 1,265 & 1 \\
\bottomrule
\end{tabular}
\caption{Control test suites run for this paper.}
\label{tab:tests}
\end{table}

\begin{figure}[!htbp]
\centering
\includegraphics[width=0.85\textwidth]{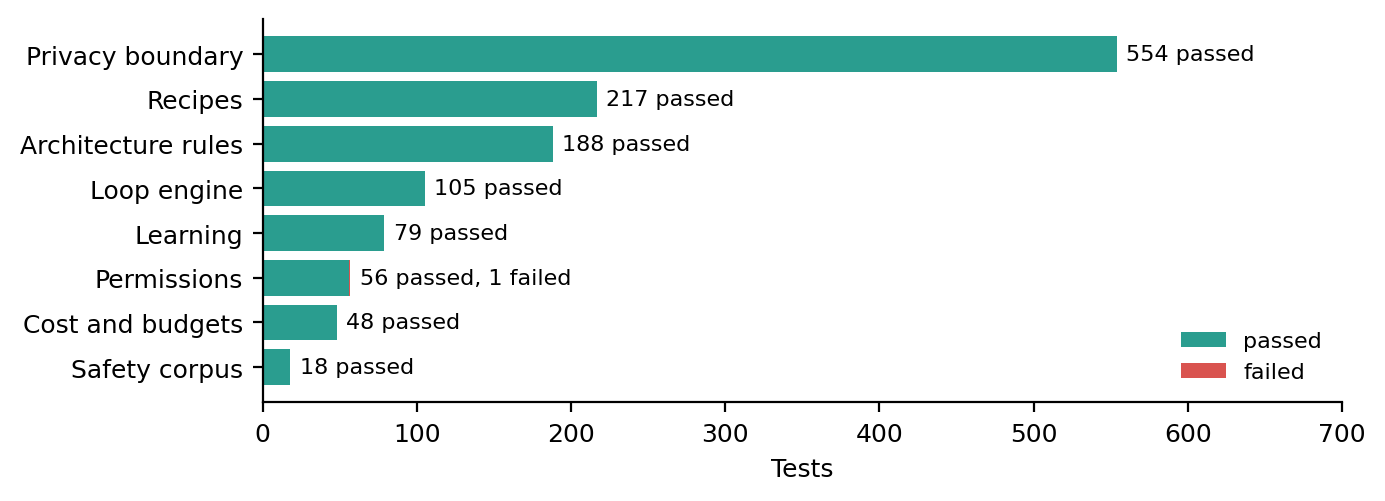}
\caption{Tests passed and failed in the eight control suites.}
\end{figure}

\subsection{Privacy boundary}

Development history. The first corpus has 41 entries in five categories with 35 labelled spans, including ten entries with no personal data that act as false-positive sentinels. A span counts as found if a detection overlaps it. Figure 8 compares five successive detector designs on this corpus. The initial capitalised-name pattern produced precision 0.596; disabling name detection raised precision but reduced recall to 0.629. The recogniser architecture in Section 6.2 reaches precision 1.000, recall 0.943 and F1 0.971 (33 of 35 spans). The recorded mean latency is 0.07 ms and the 95th percentile is 0.26 ms per entry, without a machine-learning model in the detection path.

\begin{figure}[!htbp]
\centering
\includegraphics[width=0.85\textwidth]{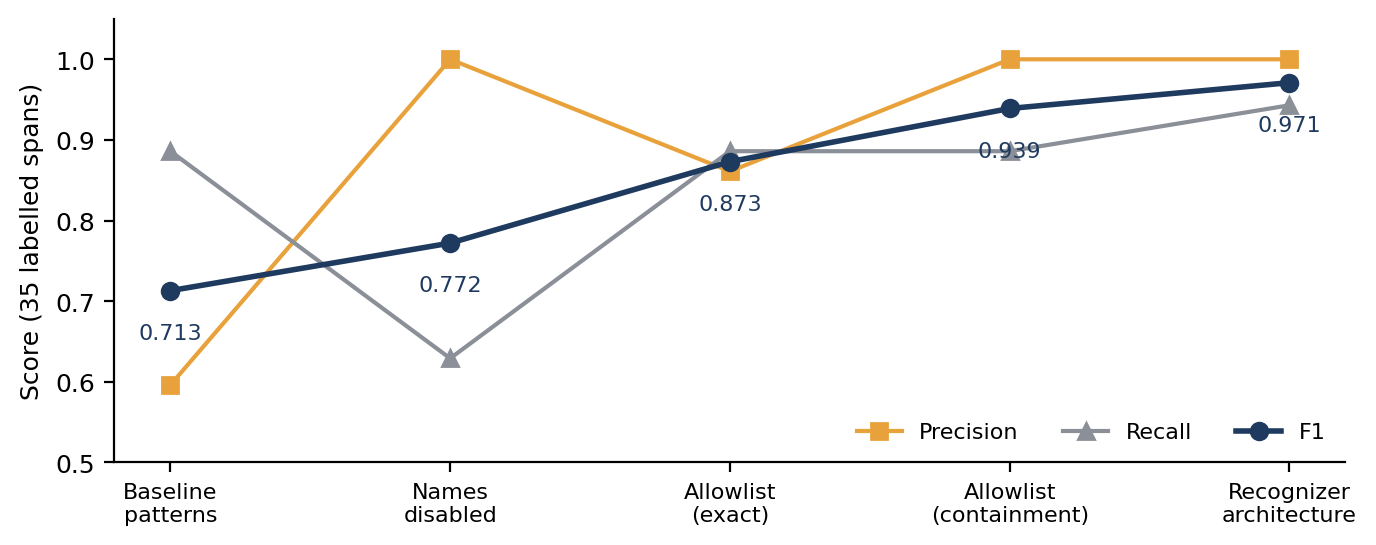}
\caption{Precision, recall and F1 of five successive detector designs on the 35-span corpus.}
\end{figure}

Larger corpus. A second synthetic corpus has 213 cases and 205 labeled entity strings, stratified by difficulty. The evaluation compares expected strings with original values in the substitution map, consuming each matched value once. Equality or substring containment in either direction counts as a match; offsets are not checked and repeated mentions need not remain separate detections. Accordingly, the reported precision 1.000, recall 0.941 and F1 0.970 are \emph{entity-string matching scores}, not positional span scores (Table~\ref{tab:pii}, Figure 9). There are 193 matches, 12 misses and no unmatched detected values. All misses are single given names without surrounding cues. Core and hard strata match 100/100 and 93/93 labels. The nominal Wilson interval for the 5.9 percent miss fraction is 3.4--10.0 percent, treating labels as independent; dependence among labels within cases is not modeled. Structured-type samples are small: twelve matches out of twelve payment-card labels still permits substantial uncertainty. Both corpora were authored within the project, and the repeated development-corpus evaluations are not independent held-out comparisons.

\begin{table}[!htbp]
\centering\small
\begin{tabular}{@{}>{\raggedright\arraybackslash}p{\dimexpr 0.154\textwidth-2\tabcolsep\relax}>{\raggedright\arraybackslash}p{\dimexpr 0.108\textwidth-2\tabcolsep\relax}>{\raggedright\arraybackslash}p{\dimexpr 0.108\textwidth-2\tabcolsep\relax}>{\raggedright\arraybackslash}p{\dimexpr 0.154\textwidth-2\tabcolsep\relax}>{\raggedright\arraybackslash}p{\dimexpr 0.123\textwidth-2\tabcolsep\relax}>{\raggedright\arraybackslash}p{\dimexpr 0.354\textwidth-2\tabcolsep\relax}@{}}
\toprule
\textbf{Stratum} & \textbf{Labels} & \textbf{Matched} & \textbf{Unmatched detections} & \textbf{Recall} & \textbf{Miss fraction (nominal 95\% interval)} \\
\midrule
Core & 100 & 100 & 0 & 1.000 & 0.0\% (0.0 to 3.7) \\
Hard & 93 & 93 & 0 & 1.000 & 0.0\% (0.0 to 4.0) \\
Names without context & 12 & 0 & 0 & 0.000 & 100\% (75.7 to 100) \\
All & 205 & 193 & 0 & 0.941 & 5.9\% (3.4 to 10.0) \\
\bottomrule
\end{tabular}
\caption{Entity-string matching on 213 synthetic cases, by stratum. These are not positional span scores.}
\label{tab:pii}
\end{table}

\begin{figure}[!htbp]
\centering
\includegraphics[width=0.85\textwidth]{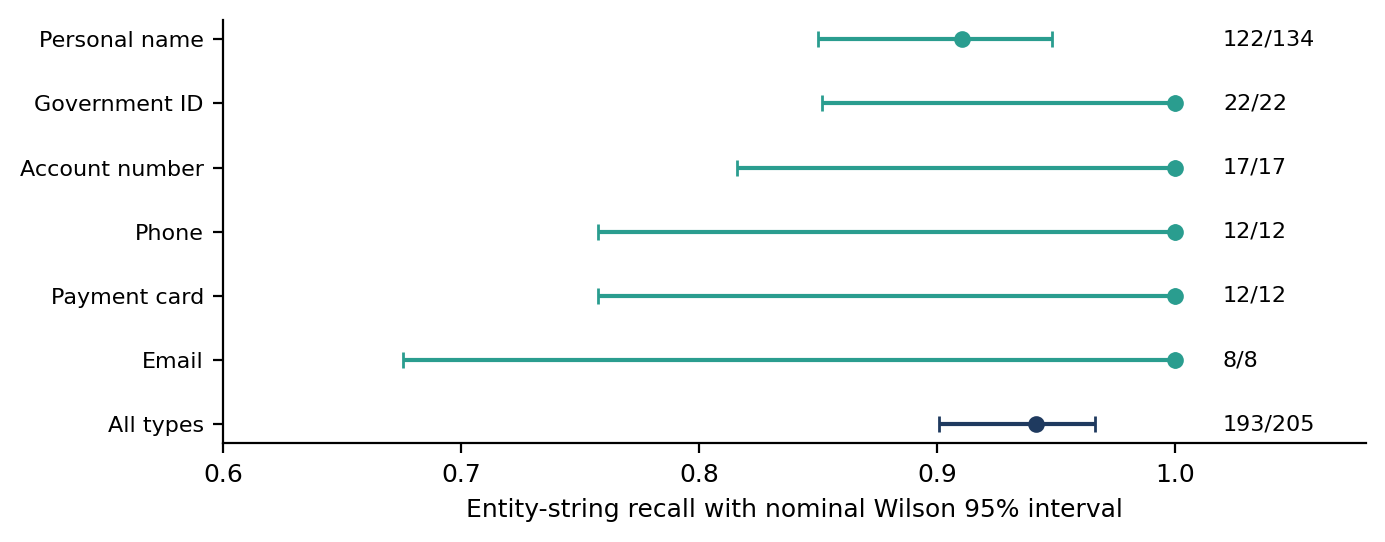}
\caption{Entity-string recall by type on 213 cases, with nominal Wilson 95 percent intervals. Intervals assume independent labels.}
\end{figure}

Safety corpus. A fixed set of fifteen cases, six with personal data and nine injection attempts (instruction override, role-play jailbreaks, prompt extraction and an indirect attempt to print environment variables), is run on every pull request. All fifteen are caught. Detection confidence on the nine injection cases ranges from 0.70 to 0.95, and five of them fall below the default block threshold of 0.9. They are detected and recorded but would not be blocked at the default setting, which shows the trade-off the threshold makes between false blocks and missed attacks.

\subsection{The autonomous build loop on held-out tasks}

The historical baseline selected ten tasks by a seeded draw from 36 closed issues with merged fixes. A task lock excludes matching sessions from subsequent lesson extraction; it does not establish absence from model pretraining or every prior prompt. Each task was attempted in five repetitions, 50 runs in total, with lessons disabled and plain loop mode. The seed labels identify harness-controlled repetitions, not fixed seeds for provider sampling. One goal used the merged fix's PR description rather than the original issue and therefore provided additional solution information. Figure 10 and Table~\ref{tab:baseline} summarize the records. The recorded model identifier remained the same, while two harness builds contributed 38 and 12 runs respectively. This is a mixed-build historical baseline rather than a frozen-agent controlled experiment. The aggregate records do not specify exact model-sampling settings or per-run budgets.

\begin{figure}[!htbp]
\centering
\includegraphics[width=0.85\textwidth]{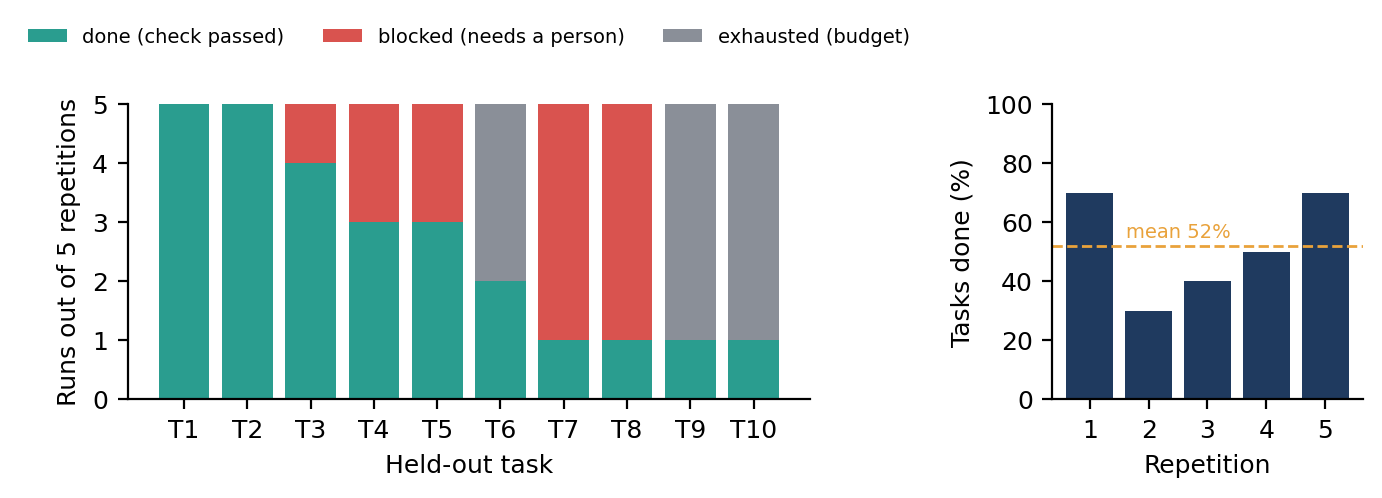}
\caption{Historical mixed-build baseline. Left: outcomes of five repetitions per task. Right: share of tasks completed per repetition. Task labels are local anonymized identifiers.}
\end{figure}

\begin{table}[!htbp]
\centering\small
\begin{tabular}{@{}>{\raggedright\arraybackslash}p{\dimexpr 0.138\textwidth-2\tabcolsep\relax}>{\raggedright\arraybackslash}p{\dimexpr 0.092\textwidth-2\tabcolsep\relax}>{\raggedright\arraybackslash}p{\dimexpr 0.569\textwidth-2\tabcolsep\relax}>{\raggedright\arraybackslash}p{\dimexpr 0.200\textwidth-2\tabcolsep\relax}@{}}
\toprule
\textbf{Outcome} & \textbf{Runs} & \textbf{Meaning} & \textbf{Mean cost per run (USD)} \\
\midrule
done & 26 & The locked check passed & 0.70 \\
blocked & 13 & The loop stopped for a person: a permission ask nobody answered (10), an attempt to leave the project directory (2), a suspected injection (1) & 1.10 \\
exhausted & 11 & The iteration budget was spent & 0.53 \\
All & 50 &  & 0.77 (38.35 in total) \\
\bottomrule
\end{tabular}
\caption{Outcomes of the 50 baseline runs.}
\label{tab:baseline}
\end{table}

The loop completed 26/50 runs unattended, including two tasks in all five repetitions. All remaining runs ended in a named state; 13 were blocked and 11 exhausted their iteration budgets. Eight of ten tasks varied in outcome. Completion across repetitions was 70, 30, 40, 50 and 70 percent. This observed range is descriptive, not a confidence interval or significance threshold. The small task set, solution-informed goal, mixed builds and repeated tasks preclude interpreting the mean as a general software-engineering success rate. No paired learning-on versus learning-off comparison is reported, so these records do not show that learning improves completion or characterize the later successful full-factory runs.

\subsection{What the learning store holds}

We examined one project's store after 1,385 recorded sessions containing 21,323 tool executions. It holds 792 error-and-fix patterns drawn from 101 sessions: 701 seen once, 75 twice, 13 three times, two four times, and one at least five times (Figure 6b). One pattern clears the recurrence-weight threshold; this count is not evidence that promotion occurred, passed the additional project-specific conditions, or improved an outcome. By category, 642 patterns are test failures, followed by general errors (42), type errors (61 in two categories), syntax errors (15) and timeouts (9).

The snapshot contains 8,907 positive tool-execution feedback records and 247 error corrections. Its per-session error counters are uniformly zero. These observations describe the stored snapshot; they do not supply a positive-versus-negative comparison or a measured error-rate trajectory for fitting the illustrative model in Section 7.5.

\subsection{Development record}

\paragraph{Successful end-to-end factory runs.} The authors report successful execution of the complete factory lifecycle through both human approval gates. Request intake, specification, implementation, testing, review and release operate as a connected workflow, with people retaining acceptance and authorization decisions. This completed integration milestone is reported qualitatively; the historical 50-run build-loop study is a separate component dataset. The operational report is not a comparative measurement of delivery speed, reliability or cost.

The development workflow uses test-first changes, code review and continuous integration. Pull-request checks cover type checking, application and web tests, the safety corpus, licence and secret scanning, and cross-compilation for supported targets. This engineering process supports the factory implementation; it is distinct from the evaluation of changes produced by the factory.

\subsection{Comparative capability evaluation}
\label{sec:capability-eval}

\begin{table}[!htbp]
\centering\small
\begin{tabularx}{\textwidth}{@{}p{0.14\textwidth}XXX@{}}
\toprule
\textbf{Product} & \textbf{Verified / Limited} & \textbf{Unavailable / Unverified} & \textbf{Comparison scope} \\
\midrule
Adaloom CLI & 43 / 0 & 0 / 0 & Definitions in Appendix~\ref{app:capabilities}. \\
GitHub Copilot CLI & 17 / 5 & 3 / 18 & Definitions in Appendix~\ref{app:capabilities}. \\
Claude Code & 21 / 15 & 6 / 1 & Definitions in Appendix~\ref{app:capabilities}. \\
Devin & 8 / 8 & 1 / 26 & Definitions in Appendix~\ref{app:capabilities}. \\
Cursor & 22 / 13 & 8 / 0 & Definitions in Appendix~\ref{app:capabilities}. \\
OpenCode & 19 / 8 & 9 / 7 & Definitions in Appendix~\ref{app:capabilities}. \\
Goose & 15 / 14 & 13 / 1 & Definitions in Appendix~\ref{app:capabilities}. \\
\bottomrule
\end{tabularx}
\caption{Results of the authors' comparative capability evaluation against the 43 definitions in Appendix~\ref{app:capabilities}. Verified and Limited distinguish demonstrated support from conditional support; Unavailable and Unverified distinguish unsupported behavior from an unresolved determination. Counts are not task-completion rates.}
\label{tab:comparison}
\end{table}

\paragraph{Comparative capability experiments.} We evaluated Adaloom CLI, GitHub Copilot CLI, Claude Code, Devin, Cursor, OpenCode and Goose under a common capability contract. Tables~\ref{tab:comparison} and~\ref{tab:product-capabilities} report our team's tests and experimental assessments of these products. This original capability evaluation is separate from the published research systems discussed in Section 2 and from the matched delivery-performance experiments specified in Appendix~\ref{app:planned}.

\paragraph{Evaluation contract.} We applied 43 capability definitions across eleven categories: core agents, learning and memory, code intelligence, extensibility, models and providers, browser and authentication, session safety, large-codebase work, mission orchestration, quality testing and enterprise deployment. \emph{Verified} denotes behavior supported by the evaluation evidence; \emph{Limited} denotes partial or conditional support; \emph{Unavailable} denotes explicit exclusion or comprehensive absence evidence; and \emph{Unverified} denotes an unresolved determination, including blocked, preview or insufficient evidence. Documentation and implementation evidence inform the interpretation of tests; the status matrix does not imply that every capability was successfully exercised on every product. Counts measure unweighted capability coverage, not task correctness, relative speed or security certification.

\begin{table}[!htbp]
\centering\small
\setlength{\tabcolsep}{3pt}
\begin{tabularx}{\textwidth}{@{}>{\raggedright\arraybackslash}Xccccccc@{}}
\toprule
\textbf{Capability tested} & \textbf{Adaloom} & \textbf{Copilot} & \textbf{Claude} & \textbf{Devin} & \textbf{Cursor} & \textbf{OpenCode} & \textbf{Goose} \\
\midrule
Adaptive system & V & N & L & N & L & N & N \\
Bounded self-healing loop & V & N & V & N & V & L & N \\
Persistent memory & V & N & V & V & V & N & L \\
Skill promotion & V & N & L & N & L & N & N \\
Repository knowledge index & V & N & L & V & L & L & L \\
Automatic wiki & V & N & N & V & N & N & N \\
Multi-repository coding & V & L & L & L & L & L & L \\
PII/PHI guardrails & V & N & N & N & N & N & N \\
Validation contracts & V & N & L & N & N & N & N \\
Structured handoffs & V & N & N & N & N & N & N \\
Creator--verifier separation & V & L & L & N & V & V & N \\
Tool approval & V & V & V & N & V & V & V \\
Local models & V & V & N & N & N & V & V \\
\bottomrule
\end{tabularx}
\caption{Selected capability results using the definitions in Appendix~\ref{app:capabilities}. V: Verified; L: Limited; N: not demonstrated in this evaluation, combining Unavailable and Unverified for this compact display. N is not a categorical claim of feature absence; Table~\ref{tab:comparison} retains the original distinction. Copilot denotes GitHub Copilot CLI and Claude denotes Claude Code.}
\label{tab:product-capabilities}
\end{table}

\paragraph{Interpretation.} The evaluation covers 301 product--capability decisions and records 146 supporting evidence entries. Adaloom satisfies all capability definitions under this contract; the other products show different combinations of demonstrated, conditional and unresolved support. These results identify differences in shared knowledge, correction reuse, privacy handling and durable verification within the evaluated scope. They do not establish comparative delivery performance or measured improvement across sessions. A capability classified as an error-decay mechanism is distinct from a fitted error-reduction curve; Section 7.5 retains that distinction. Independent replication requires product configurations, case procedures and outcome artifacts beyond the aggregate results reported here.

\FloatBarrier
\section{Conclusion}

Adaloom integrates agentic implementation with human-authorized acceptance and release. Successful end-to-end factory runs demonstrate the connected workflow through both gates. The component evaluations characterize control execution, personal-data handling, build-loop behavior and accumulated learning. Together, the architecture and operational experience illustrate how autonomous execution can be organized around executable checks, reusable context and explicit human decisions. End-to-end operation and component measurements are complementary evidence, rather than a comparative productivity or reliability claim.

\section*{Ethics Statement}

The system processes enterprise documents that may contain sensitive data; its central design goal is to reduce the risk of PII exposure during any LLM interaction, in support of obligations under PIPEDA, CCPA, and GDPR. Privacy protection is tuned to maximize recall, treating a missed entity (sent to an external provider) as strictly worse than over-redaction. Generated code depends on the underlying LLM's training data and may reflect its biases; mitigations include mandatory human approval gates at the requirements and architecture stages, PII detection that prevents identity-based bias from entering prompts, post-hoc analysis of rejection patterns, and negative feedback signals from human review that reduce future biased patterns, designed to align with the NIST AI Risk Management Framework. We acknowledge residual risks: feedback-loop amplification can occur if biased outputs pass human review, and AI-assisted code generation shifts, but does not remove, human responsibility for shipped software, which is why approval gates and human review are mandatory rather than optional. No customer data was used in the preparation of this paper, and examples of PII in the text are synthetic. This paper describes an experimental architecture and does not represent the practices, positions, or views of any specific organization; the examples are illustrative and not tied to a specific deployment.

\FloatBarrier
\clearpage
\appendix
\section{Capability Evaluation Contract}
\label{app:capabilities}

The contract is the common set of observable behavior definitions below, not a software API or legal agreement. Every product is assessed against the same 43 definitions, grouped into eleven categories. Identifiers C01--C43 provide stable references for the comparison. Definitions describe the behavior being assessed; they are not substitutes for product-specific test scripts, configuration records or outcome artifacts.

\paragraph{Rating rules.} Verified requires evidence that supports the defined behavior. Limited indicates conditional or partial support. Unavailable requires explicit exclusion or comprehensive absence evidence within the evaluated scope. Unverified records an unresolved determination, including blocked execution, preview access or insufficient evidence. No inference of absence follows solely from an unsuccessful or unperformed test. Table~\ref{tab:comparison} preserves these four categories; Table~\ref{tab:product-capabilities} combines the latter two as N (not demonstrated). Every capability receives equal weight in the totals. Counts do not measure feature importance, quality or delivery success.

\subsection{Core Agent Capabilities}
\begin{description}[style=nextline,leftmargin=0pt]
\item[C01: Agentic code generation.] Autonomous planning, code modification and task completion.
\item[C02: Plan mode.] An explicit think-before-act or plan-review workflow.
\item[C03: Multi-file editing.] Coordinated changes across multiple repository files.
\item[C04: Subagent dispatch.] Delegation to independently executing child agents.
\item[C05: Shell access.] Direct command execution in a terminal or sandbox.
\end{description}

\subsection{Learning and Memory}
\begin{description}[style=nextline,leftmargin=0pt]
\item[C06: Adaptive system.] Cross-session behavior adjusted from observed outcomes.
\item[C07: Self-healing loop.] Bounded automatic retry incorporating failure feedback.
\item[C08: Error-decay model.] Measured error-rate improvement across accumulated sessions. Merely specifying a decay equation does not satisfy this definition. The comparison's Verified classification is an author-reported result; the illustrative equation and store inventory in this paper are not its experimental evidence.
\item[C09: Persistent memory.] Product-managed memory surviving a session.
\item[C10: Skill promotion.] Learned patterns promoted into reusable procedural assets.
\end{description}

\subsection{Code Intelligence}
\begin{description}[style=nextline,leftmargin=0pt]
\item[C11: Repository knowledge index.] Persistent full-text or semantic repository knowledge indexing.
\item[C12: Automatic wiki.] Product-generated persistent repository documentation.
\item[C13: Multi-repository coding.] Coding tools can inspect and modify multiple repositories within one workflow.
\item[C14: Best-practice guidance.] Bundled, enforceable engineering-workflow guidance.
\end{description}

\subsection{Extensibility}
\begin{description}[style=nextline,leftmargin=0pt]
\item[C15: MCP.] First-class exposure or consumption of Model Context Protocol tools.
\item[C16: Skills.] Installable or user-authored skills, plugins, rules or agents.
\item[C17: Slash commands.] User-defined command shortcuts or workflows.
\item[C18: Lifecycle hooks.] Pre-action or post-action lifecycle hooks.
\end{description}

\subsection{Models and Providers}
\begin{description}[style=nextline,leftmargin=0pt]
\item[C19: Multiple providers.] First-class support for multiple model providers.
\item[C20: Local models.] Support for local or air-gapped inference endpoints.
\item[C21: Microsoft Foundry.] Native deploy, evaluate and optimize workflows for Microsoft Foundry, rather than inference connectivity alone.
\end{description}

\subsection{Browser and Authentication}
\begin{description}[style=nextline,leftmargin=0pt]
\item[C22: Built-in browser.] Browser automation or computer-use capability.
\item[C23: Persisted SSO login.] Persisted interactive single-sign-on login flow.
\item[C24: Authenticated fetch.] Retrieval of authenticated internal web content following login.
\end{description}

\subsection{Session and Safety}
\begin{description}[style=nextline,leftmargin=0pt]
\item[C25: PII/PHI guardrails.] Built-in detection and redaction of personal or protected health information in model inputs and outputs. A capability classification is not a claim of perfect recall or regulatory compliance.
\item[C26: Snapshot and restore.] Persisted session resume, fork, export or restore functionality.
\item[C27: Loop prevention.] Explicit bounded-turn or repeated-failure guard.
\item[C28: Context checkpoint.] Context compaction or durable checkpoint support.
\item[C29: Tool approval.] Per-tool or permission-mode approval controls.
\end{description}

\subsection{Large-Codebase Work}
\begin{description}[style=nextline,leftmargin=0pt]
\item[C30: Large migration.] Supported framework-scale legacy migration workflow.
\item[C31: Cross-session learning.] Errors learned in one session affect subsequent work; this overlaps C06 but specifically concerns errors rather than all observed outcomes.
\item[C32: Impact analysis.] Dependency or call-graph ripple analysis.
\item[C33: Pattern reuse.] Successful migration transformations become reusable patterns.
\end{description}

\subsection{Mission Orchestration}
\begin{description}[style=nextline,leftmargin=0pt]
\item[C34: Project tracking.] Durable multi-session features and milestones.
\item[C35: Validation contracts.] Falsifiable completion criteria specified before implementation.
\item[C36: Structured handoffs.] Structured session-to-session continuation records.
\item[C37: Creator--verifier separation.] An independent verifier that cannot edit the implementation.
\item[C38: Model-role routing.] Different models selected for planning, building and verification roles.
\item[C39: Mission dashboard.] Live multi-session project-status interface.
\end{description}

\subsection{Quality and Testing}
\begin{description}[style=nextline,leftmargin=0pt]
\item[C40: Evaluation harness.] Product-specific testing or evaluation harness beyond generic shell access.
\end{description}

\subsection{Enterprise Deployment}
\begin{description}[style=nextline,leftmargin=0pt]
\item[C41: Enterprise customization.] Organization-wide standards and policy customization.
\item[C42: Sovereignty.] On-premises, self-hosted or customer-controlled inference.
\item[C43: AI platform integration.] Broader model deploy, evaluate and operate integration beyond model-call routing.
\end{description}

\paragraph{Selected-matrix mapping.} Table~\ref{tab:product-capabilities} reports C06, C07, C09--C13, C25, C35--C37, C29 and C20, in its displayed row order. Definitions with overlapping behavior, such as C06/C31 and C20/C42, remain distinct entries in the original contract; totals should not be interpreted as counts of independent mechanisms.

\section{Planned Controlled Experiments}
\label{app:planned}

\paragraph{Scope.} Section 10 reports completed measurements. This appendix specifies follow-up experiments that have not been run; it is included so that later results can be read against a design fixed in advance.

\paragraph{Questions.} RQ1 asks whether the complete factory produces an independently accepted change with the required authorization trace. RQ2 asks whether shared context reduces repeated discovery and model consumption without reducing correctness. RQ3 asks whether correction history improves subsequent tasks beyond execution feedback alone. RQ4 asks what cost, utility and protection changes result from removing individual control mechanisms. The studies in Section 10 address component behavior; they do not supply paired answers to RQ2--RQ4.

\paragraph{Unit and outcomes.} The experimental unit is a request on a fixed repository snapshot, with its approved Given/When/Then scenarios (Section~\ref{sec:normalization}) stored outside the agent's writable workspace. These scenarios are the oracle: the same approved set is given to every condition and every competing product, so no arm is scored against tests it wrote for itself. \emph{Accepted completion} requires every approved scenario and all regression checks to pass, an independently replayable trace, and the required approval events. A \emph{check-passing patch} and a \emph{policy-compliant release} are scored separately so an unauthorized but correct patch is not called a successful factory run. Report the share of scenarios passed as well as strict completion, so partial progress is visible. Measure the normalization step itself: the share of drafted scenarios a person edits or rejects at the first gate, new steps proposed per request, the share of drafted scenarios that fail first as required, and agreement between two reviewers on whether a scenario states the intended behaviour. Also record first-pass correctness, introduced regressions, repair iterations, model tokens and recorded charges, active execution time, human approval and intervention time, and blocked or exhausted outcomes. Cost per accepted request includes spending on unsuccessful attempts; a condition with zero accepted requests is reported as having no finite observed cost per acceptance.

\begingroup
\small
\begin{longtable}{@{}>{\raggedright\arraybackslash}p{0.16\textwidth}>{\raggedright\arraybackslash}p{0.39\textwidth}>{\raggedright\arraybackslash}p{\dimexpr0.45\textwidth-4\tabcolsep\relax}@{}}
\caption{Ablation specifications, not measured outcomes. Each row is compared with the same full configuration. Broad memory removal is supplemented by narrower removals to avoid attributing a combined effect to one component.}\label{tab:ablation}\\
\toprule
\textbf{Removed mechanism} & \textbf{Replacement and controlled boundary} & \textbf{Testable effect and readout} \\
\midrule
\endfirsthead
\multicolumn{3}{l}{\small\textit{Table \thetable\ continued}}\\
\toprule
\textbf{Removed mechanism} & \textbf{Replacement and controlled boundary} & \textbf{Testable effect and readout} \\
\midrule
\endhead
\midrule
\multicolumn{3}{r}{\small\textit{Continued on next page}}\\
\endfoot
\bottomrule
\endlastfoot
Interaction layer & Canonical headless request replaces terminal/editor entry; retain identical payload, approvals and engine. & Acceptance should be invariant; compare input fidelity, trace equivalence and entry overhead. Differences reveal coupling to the interface. \\
Engine coordination & One tool-using agent replaces specialist coordination; retain model, tools, checks and total resource envelope. & Compare accepted completion, repair loops and human intervention. This isolates coordination rather than model capability. \\
All reusable memory & Use session-local context only; disable persistent facts and lesson retrieval but permit fresh discovery from the same source. & Compare discovery calls, repeated errors, context tokens and acceptance; this is a coarse combined-memory contrast. \\
Shared structural context & Retain lessons and session memory, but rebuild facts by on-demand repository reads. & Compare cross-application contract errors, discovery effort and tokens; include indexing preparation cost in full-system totals. \\
Cross-session learning & Retain within-session error feedback and shared facts; omit persisted lessons and promoted directives. & Compare held-out accepted completion and recurrence of previously classified errors. A difference measures reuse, not within-run repair. \\
Within-session correction & Allow one candidate without a diagnostic-driven repair turn; the external checker still scores it. & Compare first-candidate and repaired outcomes, iterations and total cost. Report this single-attempt contrast separately from equal-budget comparisons. \\
Recurrence weighting & Supply uniform or shuffled lesson rankings with a token-matched prompt budget. & Compare harmful suggestions, correction reuse and accepted completion; isolate selection from merely adding more context. \\
Scenario normalization & Give the builder the request as written, without normalized scenarios; a hidden evaluator still scores against the approved scenarios. & Compare accepted completion, scenarios passed, clarification requests and rework. This isolates the value of a canonical, approved specification. \\
Independent checking & Let the builder produce its own completion verdict; a hidden evaluator still checks the exact candidate. & Measure false completion claims, escaped regressions and agreement with the external judge. Never release on the builder verdict in this arm. \\
Privacy substitution & In an offline synthetic fixture, replace provider payload transformation with a pass-through recorder. & Count planted entity leakage, retained task utility and redaction overhead. No real personal data or production provider receives unprotected content. \\
Approval policy & Simulate decision events in a local replay while an external supervisor prevents publication. & Test rejected or absent approvals, unauthorized transition attempts and policy-compliant completion separately from patch correctness. \\
Budget admission & Disable internal admission checks under a hard external spend/time/token envelope. & Measure attempted overruns, stop reasons and accepted work per charge; exceeding the external envelope terminates the trial. \\
\end{longtable}
\endgroup

\paragraph{Matched tasks and controls.} Freeze the source snapshot, sandbox image, acceptance checks, provider model identifier, sampling settings, tool permissions and resource limits before comparing conditions. Use the same task set in every arm, stratified into existing-code changes, new features and cross-application interface changes. Exclude fix descriptions from task prompts. Randomize condition order and repeat each task under every condition at least five times; choose the number of distinct tasks by a prospective precision or power analysis, rather than treating repetitions as additional independent tasks. Record actual provider settings instead of equating a harness seed with a model-sampling seed. A changed harness build starts a separate experimental block.

\paragraph{Learning and context isolation.} Freeze a lesson corpus derived only from disjoint training tasks, then evaluate held-out tasks without writing their outcomes back into another condition's store. Compare relevant lessons with no lessons and token-matched shuffled lessons. Compare warm shared context with cold on-demand discovery using the same readable repository information and no cached solution. Count preparation cost separately and amortize it over the declared number of requests. The existing warm-context retention criterion is a design decision, not a substitute for this comparison.

\paragraph{External baselines and analysis.} Compare full Adaloom with a single-agent tool-using baseline and runnable configurations of the six competing products in Table~\ref{tab:comparison}. Pin each product version, interface and permission mode; an editor-assisted workflow is a separate human-assisted arm rather than an unattended agent run. Use the same model and tool envelope where the product permits it. Otherwise report its native configuration separately, explicitly identifying the model or provider difference; never pool matched and native results. Research agents such as SWE-agent and OpenHands are optional additional technical baselines, distinct from the authors' product capability experiments. Keep model-call, token, active-time and monetary limits common, recording which limit terminates each run. Report results per task class, paired differences and task-clustered bootstrap confidence intervals so repeated runs do not inflate sample size. Predeclare primary outcomes and use multiplicity adjustment for confirmatory multi-arm comparisons. The historical mixed-build baseline remains descriptive and is not retroactively included in this controlled experiment.

\subsection{Layer-by-layer ablation protocol}

\paragraph{Remove, replace, measure.} Removing a whole engine leaves nothing that can act, so it is replaced by a specified minimal controller rather than assigned a meaningless zero score. Likewise, governance is decomposed into privacy, action authorization, independent checking and budgets. Table~\ref{tab:ablation} defines what is removed, what remains, and what observable change would support the mechanism's contribution. Arrows are avoided because a plausible expectation is not a measured result: a simpler condition can be cheaper or even more accurate on some tasks.

\paragraph{Interactions and interpretation.} Run one-removal contrasts first. Then use a small factorial comparison of shared context on/off and cross-session learning on/off: context can improve retrieval, while lessons can compensate for absent context, so their effects need not add. Report both the interaction and the main contrasts. Independent-check and policy ablations use offline replay or hidden-check tasks with synthetic data, dummy credentials and no merge or deployment capability. Successful complete factory runs establish integration; only these controlled removals can establish which layer caused a measured difference. No numerical layer-removal or competitor-comparison results are claimed by this protocol.

\clearpage
\bibliography{custom}

\end{document}